\documentclass[11pt,a4paper]{article}
\usepackage[T1]{fontenc}
\usepackage{lmodern,amsmath,amssymb,graphicx,microtype}
\usepackage[margin=25mm,top=23mm,bottom=24mm]{geometry}
\usepackage[font=small,labelfont=bf,labelsep=period]{caption}
\usepackage{cite}
\usepackage{xcolor}
\definecolor{link}{HTML}{165574}
\usepackage[colorlinks,allcolors=link,bookmarksnumbered]{hyperref}
\hypersetup{pdftitle={Deep coherent anti-Stokes Raman scattering imaging via wavefront shaping},pdfauthor={Shupeng Zhao, Sylvain Gigan, Hilton B. de Aguiar}}
\begin{document}
\newgeometry{left=17mm,right=17mm,top=19mm,bottom=21mm}
\setlength{\columnsep}{6.5mm}
\renewcommand{\dbltopfraction}{.85}
\twocolumn[{\vspace*{-10pt}
\begin{center}
{\LARGE\bfseries Deep coherent anti-Stokes Raman scattering\\[3pt] imaging via wavefront shaping\par}
\vspace{12pt}
{\large Shupeng Zhao\textsuperscript{1}, Sylvain Gigan, and Hilton B. de Aguiar\textsuperscript{2}\par}
\vspace{7pt}
{\small\itshape Laboratoire Kastler Brossel, ENS-Université PSL, CNRS, Sorbonne Université,\\
Collège de France, 24 rue Lhomond, Paris, France\par}
\vspace{5pt}
{\small Correspondence: \textsuperscript{1}\href{mailto:spzhao@gmail.com}{spzhao0724@gmail.com}
\quad\textsuperscript{2}\href{mailto:h.aguiar@lkb.ens.fr}{h.aguiar@lkb.ens.fr}\par}
\end{center}
\medskip\hrule\medskip
{\small\noindent\textbf{Abstract.} Light scattering limits high-resolution optical imaging deep inside biological tissues. Wavefront shaping has emerged as a powerful approach to increase the penetration depth of optical microscopy, typically relying on fluorescence guidestars. However, fluorescence-based wavefront shaping suffers from two major limitations: photobleaching and sparse labeling, the latter limiting the accessible field of view due to the finite optical memory-effect range. Here, we demonstrate wavefront shaping guided by coherent anti-Stokes Raman scattering (CARS), a label-free nonlinear optical signal that is intrinsically immune to photobleaching and provides dense and ubiquitous feedback through its non-resonant response. We develop a single-spatial-light-modulator approach that jointly focuses the pump and Stokes fields in scattering media through alternating wavefront optimization. By exploiting the nonresonant background, conventionally considered undesirable in vibrational spectroscopy, as a ubiquitous label-free guidestar for successive wavefront optimizations, we extend imaging beyond the optical memory-effect range. We demonstrate the recovery of polymer bead images and chemically specific Raman spectra through scattering layers, as well as imaging at a nominal depth of approximately 700~$\mu$m in biological tissues. These results establish CARS as a feedback mechanism for label-free wavefront shaping and provide a scalable route toward large-field-of-view chemical imaging through scattering media.\par
\medskip\noindent\textbf{Keywords:} Wavefront shaping, coherent Raman, scattering media\par}
\medskip\hrule\vspace{8pt}}]
\begingroup
\small
\captionsetup{font=footnotesize}
\makeatletter
\renewcommand{\section}{\@startsection{section}{1}{0pt}{-2.1ex plus -.4ex}{.9ex}{\normalfont\large\bfseries}}
\renewcommand{\subsection}{\@startsection{subsection}{2}{0pt}{-1.8ex plus -.3ex}{.7ex}{\normalfont\normalsize\bfseries\raggedright}}
\makeatother
\section{Introduction}

\begin{figure*}[t]
\centering
\includegraphics[width=\linewidth]{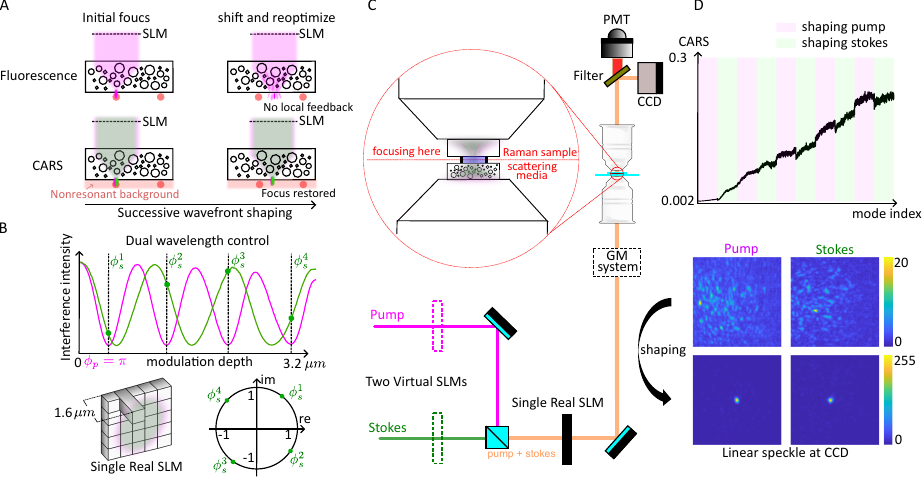}
\caption{Schematic and proof-of-principle demonstration of coherent anti-Stokes Raman scattering (CARS) guided wavefront shaping.
\textbf{(A)} Advantages of CARS feedback in successive wavefront shaping: sparse fluorescent emitters leave regions without local feedback, preventing reoptimization after displacement. In contrast, the spatially distributed nonresonant CARS background enables refocusing at successive positions, providing a scalable route to imaging beyond the memory-effect range.
\textbf{(B)} A single spatial light modulator with a modulation range of $3.2\,\mu\mathrm{m}$ simultaneously modulates the wavefronts of the 787-nm pump and 1030-nm Stokes beams. The upper panel shows the interferometric calibration curves at both wavelengths, with the $3.2\,\mu\mathrm{m}$ modulation range corresponding to approximately four and three phase cycles at 787 and 1030 nm, respectively. The lower panel illustrates how the extended modulation range allows multiple Stokes phase values to be selected while keeping the pump phase fixed. For example, when the pump phase is fixed at $\pi$, the Stokes phase can take four distinct values within a $2\pi$ interval. Compared with using two separate spatial light modulators (SLMs) to control the two wavelengths, the proposed approach delivers more than 90\% of the optical energy at each wavelength.
\textbf{(C)} Optical layout for CARS-guided wavefront shaping, in which a single physical SLM operates as two separate virtual SLMs. The pump and Stokes wavefronts are optimized sequentially, holding the Stokes wavefront fixed while optimizing the pump and vice versa.
\textbf{(D)} Proof-of-principle experimental results demonstrating CARS-guided focusing of the pump and Stokes beams through a scattering medium into dimethyl sulfoxide (DMSO). The upper panel shows the CARS signal as a function of iteration index during sequential optimization of the pump and Stokes wavefronts. The lower panel shows the linear speckle patterns before and after wavefront shaping.}
\label{fig:fig1}
\end{figure*}
Deep high-resolution optical microscopy in scattering media is a longstanding challenge \cite{gigan2022roadmap,yoon2020deep}. Spatial variations in the refractive index distort the excitation wavefront and scramble the detected light, limiting both the imaging depth and spatial resolution. Approaches ranging from coherent gating \cite{kang2015imaging,kang2017high} and computational reconstruction \cite{bertolotti2012noninvasive,katz2014single} to wavefront control \cite{vellekoop2007focusing, popoff2010measuring} have been developed to mitigate these effects. Among them, wavefront shaping offers a conceptually direct strategy: controlling the incident field so that scattered light interferes constructively at a target location \cite{vellekoop2007focusing}. Because this strategy exploits multiply scattered light, it is not intrinsically restricted to the ballistic regime, provided that sufficient feedback signal and fast wavefront control are available within the stability time of the medium. 

Fluorescence has been widely used as a feedback mechanism for noninvasive wavefront shaping in biological microscopy \cite{katz2014noninvasive,boniface2019noninvasive,papadopoulos2017scattering,may2021fast,rauer2022scattering}, often meeting the speed and signal strength requirements for efficient wavefront shaping experiments. Nevertheless, fluorescence-based guiding mechanism presents two practical challenges. First, photobleaching can progressively deplete the feedback signal during repeated measurements, particularly as optimization increases the local excitation intensity \cite{katz2014noninvasive,rauer2022scattering}. Second, sparse fluorescent labeling limits the extension of the imaging field of view beyond the optical memory-effect range \cite{feng1988correlations,freund1988memory}. Although extending the imaging field-of-view  has received considerable attention \cite{papadopoulos2020dynamic,rauer2022scattering,boniface2020noninvasive,zhu2022large}, the extension achieved by those methods remains limited.  This limitation fundamentally stems from a central issue that cannot be resolved in sparsely labeled samples: once two emitters lie beyond each other's memory-effect range, the absence of correlation between them prevents their relative positions from being determined \cite{zhao2024single}. These limitations motivate a feedback mechanism that can support repeated optimization across the sample without relying on sparse fluorescent labels.

Coherent anti-Stokes Raman scattering (CARS) offers an attractive route to such feedback while providing intrinsic chemical information \cite{duncan1982scanning,zumbusch1999three}. Although CARS signals are generally weaker than those obtained from bright fluorescent labels, this disparity is less pronounced when comparing to endogenous autofluorescence in biological tissues. Meanwhile, recent advances in laser sources based on optical parametric amplification (OPA) \cite{ding2026micromolar} further narrow this gap by enabling efficient excitation of CARS, particularly its nonresonant response, making CARS-based wavefront shaping experimentally feasible. As a label-free nonlinear optical process, CARS avoids the depletion of fluorescent labels by photobleaching and supports repeated measurements for wavefront optimization. Moreover, its nonresonant electronic response \cite{cheng2004coherent}, an ubiquitous signal in condensed matter and usually treated as an unwanted background in vibrational spectroscopy \cite{evans2004coherent,vartiainen2006direct,liu2009broadband,berto2012wide,zhao2025computational}, provides a uniformly distributed source of feedback signal, even where strong vibrational resonances are absent \cite{camp2014high}. This nonresonant background provides continuous feedback for successive wavefront optimizations, offering a scalable strategy for extending the imaging field of view beyond the memory-effect range, as illustrated in Fig.~\ref{fig:fig1}A.

Several works have attempted to increase the depth of Raman-based sensing but a compromise with imaging speed still exists. Previous studies have demonstrated spontaneous-Raman-guided focusing and adaptive correction \cite{tian2022noninvasive,munoz2025confocal,paniagua2018enhanced,thompson2016wavefront}, although the weak spontaneous Raman signal imposes a substantial photon-budget constraint. Stimulated Raman scattering has also benefited from adaptive optics \cite{wright2007adaptive,wang2024stimulated,wang2025polychromatic}, but restricted to the ballistic regime. CARS imaging through scattering media was demonstrated using wavefront corrections derived from previously measured transmission matrices, an approach that required optical access to the distal side of the scattering medium \cite{hofer2020coherent}. Closed-loop accumulation of single scattering (CLASS) subsequently represented an advance toward noninvasive CARS imaging by enabling wavefront correction from intrinsic elastic backscatter collected on the illumination side, but the CARS signal itself was not used as feedback for wavefront shaping \cite{lim2022adaptive}. A first challenge for CARS-guided wavefront shaping in strong scattering regime is the coordinated control of the pump and Stokes fields to maintain their spatial overlap, while the second challenge is to have sufficient initial signal for feedback. Here, we address these challenges by using a single spatial light modulator with an extended optical path modulation range for dual-wavelength wavefront control \cite{jesacher2014colour} and by exploiting the strong and ubiquitous nonresonant CARS background to provide sufficient initial feedback and sustain successive local optimizations. We demonstrate chemical imaging and spectroscopy through scattering layers and extend imaging beyond the memory-effect range in both model samples and biological tissues.

\section{Results}

\subsection{Dual-wavelength wavefront shaping}

We introduce a dual-wavelength wavefront-shaping approach for CARS, using a single large phase modulation range SLM to control both the pump and Stokes wavefronts. The approach exploits the wavelength dependence of phase modulation over an extended modulation range to provide effectively low-resolution independent control of the two excitation beams.

The principle of dual-wavelength control is illustrated in Fig.~\ref{fig:fig1}B. The SLM provides an optical path modulation range of $3.2\,\mu\mathrm{m}$, corresponding to approximately four phase cycles at the pump wavelength of 787~nm and three phase cycles at the Stokes wavelength of 1030~nm. This extended modulation range provides an additional degree of freedom for controlling the two wavefronts. For example, four distinct Stokes phase values are accessible while maintaining a pump phase of $\pi$, as shown in the lower panel of Fig.~\ref{fig:fig1}B. Based on this principle, we select SLM patterns during wavefront shaping that best satisfy the phase requirements of both wavelengths. An optical path modulation range equal to the synthetic wavelength, $\Lambda = \lambda_{\mathrm{p}}\lambda_{\mathrm{s}}/|\lambda_{\mathrm{s}}-\lambda_{\mathrm{p}}|$, produces a $2\pi$ change in the relative phase between the two wavelengths. Our SLM modulation range of  $3.2\,\mu\mathrm{m}$ approaches $\Lambda \approx 3.34\,\mu\mathrm{m}$ and therefore spans nearly a full relative-phase cycle. When the phase at one wavelength is held fixed, the available SLM settings provide multiple discrete phase choices at the other wavelength, distributed around the full $0$--$2\pi$ phase cycle. Compared with using two separate SLMs to control the pump and Stokes beams, this implementation requires only a single SLM while delivering more than 90\% of the optical energy at each wavelength (see Supplementary Information for detail).

Figure~\ref{fig:fig1}C shows a schematic of the experimental setup. The pump and Stokes beams are combined and directed onto a single SLM, and the generated CARS signal is detected in transmission. To validate our approach under strong scattering conditions, we use a 1-mm-thick coverslip with a surface that has been roughened as the scattering medium. On the transmission side, a dichroic mirror directs the excitation beam toward a camera to monitor the speckle patterns formed at the two wavelengths. While we perform our demonstrations in transmission geometry given the stronger signal emission, epi geometries for optically thicker media could be equally implemented \cite{Evans2005,Saar2010}.

To implement dual-wavelength wavefront shaping in practice, we define two virtual SLMs, SLM1 and SLM2, corresponding to the pump and Stokes beams, respectively, while physically implementing both phase patterns using the single SLM. We optimize the two wavefronts sequentially, starting with the pump for faster convergence: the phase pattern of SLM1 is varied while that of SLM2 remains fixed, and vice versa when optimizing the Stokes beam. For each pair of virtual phase patterns, an optimization algorithm determines the SLM pattern that best approximates the target phase profiles at both wavelengths simultaneously. Details of the dual-wavelength joint wavefront shaping and pattern-selection algorithm are provided in Materials and Methods.

We first demonstrate this strategy by focusing the pump and Stokes beams through a scattering medium into dimethyl sulfoxide (DMSO). The measured CARS signal increases 100 times during sequential optimization of the two wavefronts (Fig.~\ref{fig:fig1}D, upper panel). Linear images of the excitation fields acquired before and after optimization show the redistribution of the initially scattered light into localized foci (Fig.~\ref{fig:fig1}D, lower panel). Together, these measurements demonstrate that CARS feedback can guide the joint optimization of the two excitation fields in a scattering medium and validate dual-wavelength wavefront control using a single SLM with an extended optical path modulation range.

\begin{figure}[htbp]
\centering
\includegraphics[width=\linewidth]{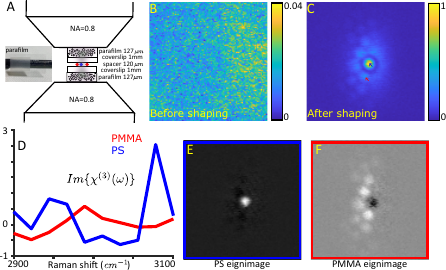}
\caption{
CARS-guided wavefront shaping for chemical imaging through scattering layers.
\textbf{(A)} Schematic of the experimental geometry. Poly(methyl methacrylate) (PMMA) beads (5~$\mu$m in diameter) and polystyrene (PS) beads (6~$\mu$m in diameter) are placed between two 1-mm-thick coverslips, with Parafilm layers on the outer sides serving as scattering media.
\textbf{(B,C)} CARS images before (B) and after (C) wavefront shaping, demonstrating successful recovery of the sample image. 
\textbf{(D)} Imaginary part of the third-order nonlinear susceptibility, $\mathrm{Im}\{\chi^{(3)}(\omega)\}$, for PS (blue) and PMMA (red), extracted at the positions indicated by the arrows in (C) from hyperspectral images acquired using pulse shaping after wavefront optimization.
\textbf{(E,F)} Chemical eigenimages of PS (E) and PMMA (F), obtained by spectral decomposition of the same hyperspectral images.
}
\label{fig:fig2}
\end{figure}

\subsection{Chemical imaging through scattering layers}
\begin{figure*}[t]
\centering
\includegraphics[width=\linewidth]{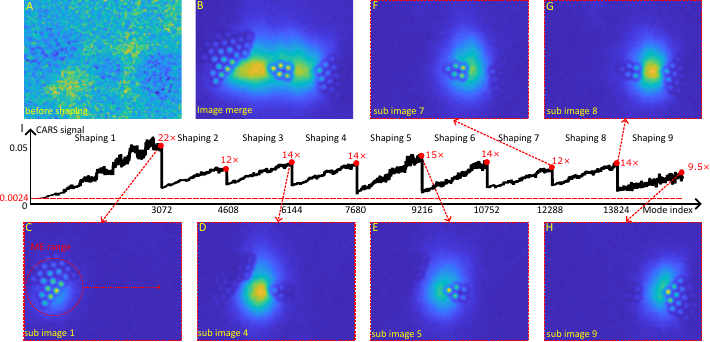}
\caption{
 Imaging beyond the memory effect range via successive wavefront optimizations guided by nonresonant background.
\textbf{(A,B)} CARS images before wavefront shaping (A) and after successive wavefront shaping (B). The image in (B) is obtained by averaging all acquired subimages.
\textbf{(C)} Galvanometer-scanned CARS image after the first wavefront shaping. The red circle indicates the approximate memory-effect range, and the arrow illustrates the direction of the subsequent scan displacement. The galvanometer is then displaced within this range, and wavefront shaping is repeated at the new position to restore the focus. Repeating this procedure progressively extends the accessible field of view beyond the initial memory-effect range.
\textbf{(D--H)} Representative subimages acquired after successive wavefront shaping at different scan positions.
\textbf{(I)} CARS signal as a function of mode index during nine successive wavefront-shaping steps. From the second step onward, each optimization starts with the correction obtained in the preceding step, which remains partially effective at the displaced position, yielding an initial signal above the unoptimized level.
}
\label{fig:fig3}
\end{figure*}

We next demonstrate chemical imaging through scattering layers using the proposed method. The sample consists of 5~$\mu$m poly(methyl methacrylate) (PMMA) beads and 6~$\mu$m polystyrene (PS) beads placed between two 1-mm-thick coverslips, with parafilm layers on the outer surfaces acting as scattering media (Fig.~\ref{fig:fig2}A). In the scattering regime considered here, the excitation speckle envelope retains memory of the nominal geometrical focus \cite{vesga2019focusing}. Although scattering randomizes the focal intensity distribution, the excitation speckle remains concentrated within an envelope having an equivalent beam waist. The 1-mm-thick coverslips separate the scattering layers from the sample to provide a lateral memory-effect range exceeding 10~$\mu$m, representative of the spatial extent over which local wavefront corrections remain effective in deep-tissue imaging \cite{papadopoulos2017scattering,may2021fast}.

During wavefront optimization, we use a broadband pump/probe pulse together with a narrowband Stokes pulse to favor the nonresonant contribution to the detected CARS signal. This excitation scheme is chosen to minimize differences in feedback strength between chemical components \cite{camp2014high}, thereby reducing the tendency of the optimization to favor regions with stronger vibrational resonances. Together with the retained excitation envelope, this is expected to favor refocusing near the nominal beam waist and provide a degree of depth sectioning.

Before wavefront shaping, CARS images acquired by scanning with the galvanometer mirror (GM) system show detectable signals but no resolved bead structures because of scattering (Fig.~\ref{fig:fig2}B). Optimizing the pump and Stokes wavefronts reveals the sample structure within the memory-effect range using the same scanning procedure (Fig.~\ref{fig:fig2}C). After optimization, we acquire hyperspectral CARS images while keeping the spatial wavefront correction unchanged. Spectral information is obtained solely by varying the spectral phase through pulse shaping, following a principle analogous to single-pulse coherent Raman spectroscopy \cite{dudovich2002single,oron2002single}. Compared to our previous amplitude-modulation scheme \cite{zhao2025computational}, this phase-control-only allows for increasing the optical throughput of the spectroscopy part, an aspect important to excite nonlinear optical signals at depth as the development of the speckle pattern significantly decreases local fluence. Details of the spectral acquisition and retrieval procedure are provided in the Supplementary Information.

From these measurements, we recover the imaginary part of the third-order nonlinear susceptibility, $\mathrm{Im}\{\chi^{(3)}(\omega)\}$. Spectra extracted at the two positions indicated in Fig.~\ref{fig:fig2}C exhibit distinct signatures associated with PS and PMMA (Fig.~\ref{fig:fig2}D). Spectral decomposition of the same hyperspectral dataset yields chemical eigenimages that distinguish the spatial distributions of the two components (Fig.~\ref{fig:fig2}E and F). These results demonstrate that a single spatial wavefront correction supports both image recovery and subsequent chemically specific spectral measurements through scattering layers.

\subsection{Extending the field of view beyond the memory-effect range}

A wavefront correction optimized for one spatial position remains effective only over a limited spatial region. Within this optical memory-effect range, a linear phase ramp added to the optimal wavefront allows for spatially scanning the excitation beam focus however only partially preserving its quality. At larger focus displacements, the memory-effect starts fading and the correction becomes less effective with the focus loosing brightness, hence restricting the field of view accessible with a single optimized wavefront. Extending this range through successive optimizations poses a particular challenge for fluorescence-guided wavefront shaping in sparsely labeled samples: regions without fluorophores provide no fluorescence feedback, interrupting the optimization process. In CARS experiments, by contrast, the ubiquitous nonresonant response is present throughout the sample, providing feedback even in regions lacking strong vibrational resonances. This background therefore serves a useful role in extending the imaging range by enabling successive wavefront optimizations across different sample regions.

To test this concept, we use PS beads (4.5~$\mu$m in diameter) immersed in deuterated DMSO, with the same sample geometry as in Fig.~\ref{fig:fig2}A and Parafilm layers introducing scattering into both the excitation and collection paths. The procedure begins with wavefront optimization at an initial position, followed by raster scanning to acquire a local image (Fig.~\ref{fig:fig3}C). We then shift the scan position by a distance within the current memory-effect range while retaining the existing wavefront correction. Although the nonlinear dependence of CARS on the excitation intensities leads to a substantial signal decrease, a weakened focus persists at the displaced position. Reoptimizing the wavefront before this focus breaks up into speckle restores a well-defined focus and establishes a new locally corrected imaging region. Repeating this procedure progressively extends the accessible field of view beyond the range of the initial correction. The choice of displacement step size involves a trade-off between imaging efficiency and optimization robustness: smaller steps require more optimization cycles to cover a given field of view, whereas excessively large steps may prevent reliable reoptimization based on the preceding wavefront correction.

Fig.~\ref{fig:fig3}D--H shows representative subimages acquired during this process. All nine subimages are provided in the Supplementary Information. Directly averaging all nine subimages yields the extended image in Fig.~\ref{fig:fig3}B, without additional localization, image registration, or stitching. The resulting image reveals structures that are not resolved before wavefront shaping (Fig.~\ref{fig:fig3}A) and shows no apparent misalignment artifacts. This spatial consistency supports the interpretation that each reoptimization reinforces the residual weak focus inherited from the preceding correction, rather than converging to a different location. In particular, Fig.~\ref{fig:fig3}D shows refocusing in the surrounding deuterated DMSO rather than on a PS bead, with feedback supplied solely by the nonresonant background. This demonstrates that wavefront optimization can proceed in regions without resonant targets.

The CARS signal recorded during nine successive wavefront-shaping steps is shown in Fig.~\ref{fig:fig3}I, with the enhancement factor for each optimization indicated on the trace. Relative to the initial unoptimized signal level, the nine optimizations yield a mean enhancement factor of 14 and a maximum of 22. From the second step onward, each optimization starts above the initial unoptimized level of 0.0024, marked by the red dashed line in Fig.~\ref{fig:fig3}I. This elevated starting signal is consistent with partial preservation of the preceding correction after displacement, allowing successive optimization across multiple locally corrected regions without restarting from an uncorrected wavefront at each position.

\subsection{Imaging inside biological tissues}

Finally, we apply the approach to turkey and chicken tissues. Tissue samples initially thick are compressed between two coverslips separated by a 920~$\mu$m-thick spacer. Imaging is performed at a nominal depth of approximately 700~$\mu$m from the illumination side, determined from the translation-stage displacement. At this depth, the uncorrected CARS images are severely degraded (Fig.~\ref{fig:fig4}A,D).

In turkey tissue, wavefront shaping enhances the CARS signal by a factor of 7.6 and reveals tissue features that are poorly resolved before correction at this depth (Fig.~\ref{fig:fig4}A,C). Following optimization, we recover spectra of $\mathrm{Im}\{\chi^{(3)}(\omega)\}$ at the two positions indicated by the arrows in Fig.~\ref{fig:fig4}C. Both spectra exhibit a prominent band near 2925~cm$^{-1}$, consistent with predominantly protein-associated contrast \cite{lu2015label} (Fig.~\ref{fig:fig4}C, inset). These results demonstrate the recovery of both structural and vibrational information deep within the tissue.

We further demonstrate imaging beyond the memory-effect range in chicken tissue (Fig.~\ref{fig:fig4}D--F). The first wavefront optimization restores a localized imaging region (Fig.~\ref{fig:fig4}F). We then successively displace and reoptimize the focus along the scan trajectory, correcting nine distinct patches with a mean CARS signal enhancement factor of 4.9 across the nine optimizations. Directly averaging the nine acquired subimages yields the extended image in Fig.~\ref{fig:fig4}E, revealing tissue structures over a larger field of view than that accessible with the initial correction alone. All nine subimages and the corresponding optimization traces are provided in the Supplementary Information.

\begin{figure}[htbp]
\centering
\includegraphics[width=\linewidth]{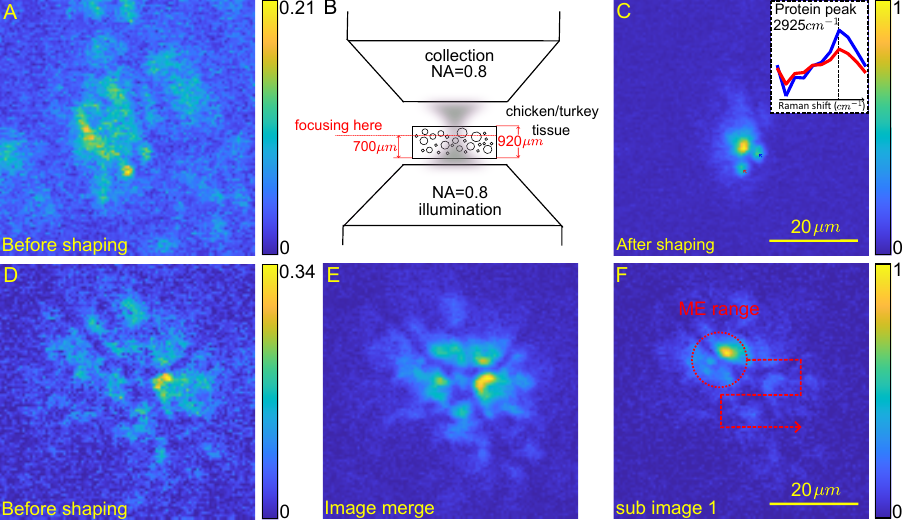}
\caption{
CARS-guided wavefront shaping for imaging deep inside biological tissues.
\textbf{(A,C)} CARS images of turkey tissue before (A) and after (C) wavefront shaping, acquired at a depth of approximately 700~$\mu$m, where image quality is severely degraded without wavefront correction. The inset in (C) shows spectra of $\mathrm{Im}\{\chi^{(3)}(\omega)\}$ measured at two selected positions after wavefront shaping, indicating predominantly protein-associated contrast.
\textbf{(B)} Experimental geometry. Chicken or turkey tissue with a thickness of 920~$\mu$m is imaged at a depth of approximately 700~$\mu$m from the illumination side. Two objectives with a numerical aperture of 0.8 are used for illumination and collection.
\textbf{(D--F)} CARS imaging beyond the optical memory-effect range in chicken tissue: image before wavefront shaping (D), subimage acquired after the first wavefront optimization (F), and merged image obtained from subimages acquired after successive wavefront optimizations (E). The red circle in (F) indicates the approximate memory-effect range, and the dashed arrows illustrate the scan trajectory used for successive optimizations.
}
\label{fig:fig4}
\end{figure}

\section{Discussion and conclusion}

We have demonstrated an efficient CARS-guided wavefront shaping method using a single SLM to control the pump and Stokes wavefronts. The approach restores chemical imaging and spectroscopy through scattering layers and enables imaging deep within biological tissues. By exploiting the spatially distributed nonresonant background as feedback, successive local optimizations extend the field of view beyond the memory-effect range.

An important distinction from fluorescence-guided wavefront shaping is the coherent nature of CARS emission. In a transmission matrix description, the excitation fields propagate from the SLM to the sample, while a different transmission matrix maps the generated nonlinear field onto the detector. For fluorescence, emission from independent sources adds incoherently. For CARS, interference between contributions from different source positions can additionally influence the detected signal. However, spatial integration over many collected spatial modes is expected to reduce sensitivity to phase-dependent redistribution of the emitted light, that is, our detection geometry is analogous to that used for incoherent nonlinear signals. 

A second consideration concerns nonlinear feedback in volumetric samples. Katz et al. showed that, for an idealized Gaussian beam in a thick, homogeneous fluorescent medium, the increase in two-photon excitation intensity upon tighter focusing is offset by the reduction in excitation volume, leaving the integrated signal independent of the beam waist \cite{katz2014noninvasive}. This result identifies a limitation of nonlinear and quadratic feedback in 3D volumetric sources, rather than excluding focusing in different source geometries. Indeed, Rauer et al. subsequently demonstrated focusing with two-photon fluorescence feedback in volumetric samples, although the integrated signal enhancement was relatively small \cite{rauer2022scattering}. In our experiments, the CARS signal increases even when only the pump wavefront is optimized while the Stokes wavefront remains nominally fixed. The spatial distribution of the fixed Stokes field weights the contribution of different sample positions to the CARS feedback and may favor localized overlap of the two excitation fields. This interpretation is further supported by the observed convergence during Stokes optimization: although the local CARS intensity depends linearly on the Stokes intensity, the nominally fixed pump field provides a spatial weighting through its squared intensity. The two excitation fields can therefore provide spatial selectivity for each other's optimization, distinguishing this approach from uniformly weighted fluorescence feedback in a homogeneous volumetric sample.

These results establish the ubiquitous nonresonant CARS signal as a useful source of feedback for label-free large field-of-view wavefront control, while retaining access to chemically specific information through spectral measurements. Combining dual-wavelength correction with successive local optimization provides a scalable strategy for chemical imaging beyond memory-effect region.

\section{Materials and Methods}

\subsection{Experimental setup}

The complete experimental setup is illustrated in Fig.~\ref{fig:sup2} in the Supplementary Information. A laser system comprising a Carbide laser and an optical parametric amplifier (I-OPA, Light Conversion) provides the pump/probe and Stokes beams at a repetition rate of 2~MHz. The broadband pump/probe pulses have a duration of approximately 60~fs and a tunable central wavelength near 790~nm. The Stokes beam is spectrally filtered using a pulse shaper with a fixed slit to produce narrowband picosecond pulses centered at 1030~nm. A programmable pulse shaper in the pump/probe arm incorporates a spatial light modulator (PLUTO NIR-II, HOLOEYE) to control the spectral phase for spectroscopic measurements. The two beams are combined using dichroic mirrors (FF980, Semrock) and directed onto a single segmented spatial light modulator (Kilo-DM, Boston Micromachines) for dual-wavelength wavefront control. The combined beams subsequently pass through a two-axis galvanometric scanning system (two GVS001 mirrors, Thorlabs) before entering the microscope. Two identical objectives (LWD-PF, $16\times$, NA~0.8, Nikon) are used for sample illumination and forward collection of the CARS signal. The collected signal passes through two short-pass filters (FESH0700, Thorlabs) to reject the excitation light before detection with a photomultiplier module (C14455-3050GA, Hamamatsu). A lock-in amplifier (MFLI, Zurich Instruments) is used for noise reduction and signal demodulation, and a data acquisition board (USB-6356, National Instruments) records the signal. The average powers of the broadband pump/probe and narrowband Stokes beams, measured at the back focal plane of the illumination objective, are 10 and 8~mW, respectively.

\subsection{Joint wavefront shaping algorithm}

The pump and Stokes wavefronts are optimized in alternating rounds using the DASH algorithm \cite{may2021fast}. During each round, only one virtual SLM is updated, while the other remains fixed. For example, during pump optimization, the target pump field $E_{\mathrm{p}}$ changes throughout the iterations, whereas the target Stokes field $E_{\mathrm{s}}$ remains unchanged. Their roles are exchanged in the next round. For every trial pattern evaluated during optimization, the two target phase distributions are converted into a single physical SLM pattern using the procedure summarized in Table~\ref{tab:mask_selection}. For each SLM segment, we enumerate the optical path values corresponding to each target phase within the available modulation range, select the closest pair for the two wavelengths, and assign their arithmetic mean to the segment. The resulting SLM pattern approximates both target phase distributions, and the measured CARS intensity provides feedback for the optimization.

\begin{table}[htbp]
\centering
\caption{Selection of a joint SLM pattern.}
\label{tab:mask_selection}
\footnotesize
\begin{tabular}{@{}p{\linewidth}@{}}
\hline
\textbf{Inputs:} Target fields $E_{\mathrm{p}},E_{\mathrm{s}}$;
wavelengths $\lambda_{\mathrm{p}},\lambda_{\mathrm{s}}$;
optical path modulation range $h$. \\
\textbf{Output:} SLM optical path pattern $d$. \\
\hline
\textbf{for each} SLM segment $j$ \textbf{do} \\
\quad \textbf{for} $k\in\{\mathrm{p},\mathrm{s}\}$ \textbf{do} \\
\qquad $\theta_{k,j}
\leftarrow \lambda_k[\arg(E_{k,j})+\pi]/(2\pi)$. \\
\qquad Enumerate admissible optical path values: \\
\qquad $\mathcal{D}_{k,j}\leftarrow
\{\theta_{k,j}+n\lambda_k:
n\in\mathbb{Z}_{\geq0},\
\theta_{k,j}+n\lambda_k<h\}$. \\
\quad \textbf{end for} \\
\quad Select the closest pair: \\
\qquad $(u^*,v^*)\leftarrow
\displaystyle\arg\min_{\substack{
u\in\mathcal{D}_{\mathrm{p},j}\\
v\in\mathcal{D}_{\mathrm{s},j}}}|u-v|$. \\
\quad Assign their mean: $d_j\leftarrow(u^*+v^*)/2$. \\
\textbf{end for} \\
\textbf{return} $d$. \\
\hline
\end{tabular}
\vspace{8pt}
\end{table}

All wavefront-shaping experiments use a Hadamard basis with eight phase steps per mode. The SLM operates at a refresh rate of 300~Hz. The measurements in Fig.~\ref{fig:fig1} use 1,024 modes, whereas all subsequent measurements use 192 modes restricted to a circular region of the SLM, corresponding to 5.12~s per optimization round, excluding additional acquisition and processing overhead. For the measurements in Fig.~\ref{fig:fig2}, wavefront optimization is performed over 16 rounds, with eight rounds each for the pump and Stokes wavefronts, corresponding to approximately 82~s. For the successive optimizations in Fig.~\ref{fig:fig3}, the initial memory-effect region is optimized over 16 rounds, with eight rounds each for the pump and Stokes wavefronts, corresponding to approximately 82~s. Each subsequent region is optimized over eight rounds, with four rounds per wavelength, corresponding to approximately 41~s, taking advantage of the partially preserved focus provided by the preceding correction. For the tissue measurements in Fig.~\ref{fig:fig4}D--F, the initial region is optimized over 24 rounds, with 12 rounds per wavelength, corresponding to approximately 123~s. Each subsequent region is optimized over 16 rounds, with eight rounds per wavelength, corresponding to approximately 82~s. Residual oscillations in the CARS signal are observed when switching between pump and Stokes optimization, particularly toward the end of the optimization traces. These oscillations are consistent with imperfect independent control of the two wavefronts by the single SLM: updating one virtual SLM changes the joint SLM pattern and can therefore introduce residual phase changes at the wavelength whose virtual SLM is held fixed.

\paragraph*{Author contributions.} S.Z. initiated the project. S.Z., S.G., and H.B.d.A. developed the methodology and wrote the manuscript. H.B.d.A. supervised the project.

\paragraph*{Competing interests.} The authors declare no competing interest.

\paragraph*{Data and code availability.} All the experimental data accompanying this article, together with the MATLAB code for data analysis and joint wavefront shaping simulations, are available on Zenodo at \url{https://doi.org/10.5281/zenodo.24198030}.

\paragraph*{Acknowledgments.} This work was supported by the Ville de Paris (Emergence(s) program, project INSPECT), the French National Research Agency (ANR, project NAPOLEON, ANR-24-CE09-1602), and the Chan Zuckerberg Initiative (grant 2020-225346). The authors used AI tools to assist with language editing and manuscript preparation. All AI-assisted content was reviewed and revised by the authors, who take full responsibility for the final manuscript.

\phantomsection
\addcontentsline{toc}{section}{References}
\bibliographystyle{unsrt}
{\footnotesize\bibliography{references}}

@article{gigan2022roadmap,
  title   = {{Roadmap on wavefront shaping and deep imaging in complex media}},
  author  = {Gigan, Sylvain and Katz, Ori and de Aguiar, Hilton B. and
             Andresen, Esben Ravn and Aubry, Alexandre and Bertolotti, Jacopo and
             Bossy, Emmanuel and Bouchet, Dorian and Brake, Joshua and
             Brasselet, Sophie and Bromberg, Yaron and Cao, Hui and
             Chaigne, Thomas and Cheng, Zhongtao and Choi, Wonshik and
             {\v{C}}i{\v{z}}m{\'a}r, Tom{\'a}{\v{s}} and Cui, Meng and
             Curtis, Vincent R. and Defienne, Hugo and Hofer, Matthias and
             Horisaki, Ryoichi and Horstmeyer, Roarke and Ji, Na and
             LaViolette, Aaron K. and Mertz, Jerome and Moser, Christophe and
             Mosk, Allard P. and P{\'e}gard, Nicolas C. and Piestun, Rafael and
             Popoff, Sebastien and Phillips, David B. and Psaltis, Demetri and
             Rahmani, Babak and Rigneault, Herv{\'e} and Rotter, Stefan and
             Tian, Lei and Vellekoop, Ivo M. and Waller, Laura and
             Wang, Lihong and Weber, Timothy and Xiao, Sheng and Xu, Chris and
             Yamilov, Alexey and Yang, Changhuei and Y{\i}lmaz, Hasan},
  journal = {Journal of Physics: Photonics},
  volume  = {4},
  number  = {4},
  pages   = {042501},
  year    = {2022},
  doi     = {10.1088/2515-7647/ac76f9}
}

@article{yoon2020deep,
  title   = {{Deep optical imaging within complex scattering media}},
  author  = {Yoon, Seokchan and Kim, Moonseok and Jang, Mooseok and
             Choi, Youngwoon and Choi, Wonjun and Kang, Sungsam and
             Choi, Wonshik},
  journal = {Nature Reviews Physics},
  volume  = {2},
  number  = {3},
  pages   = {141--158},
  year    = {2020},
  doi     = {10.1038/s42254-019-0143-2}
}

@article{kang2015imaging,
  title   = {{Imaging deep within a scattering medium using collective accumulation of single-scattered waves}},
  author  = {Kang, Sungsam and Jeong, Seungwon and Choi, Wonjun and
             Ko, Hakseok and Yang, Taeseok D. and Joo, Jang Ho and
             Lee, Jae-Seung and Lim, Yong-Sik and Park, Q-Han and
             Choi, Wonshik},
  journal = {Nature Photonics},
  volume  = {9},
  pages   = {253--258},
  year    = {2015},
  doi     = {10.1038/nphoton.2015.24}
}

@article{kang2017high,
  title   = {{High-resolution adaptive optical imaging within thick scattering media using closed-loop accumulation of single scattering}},
  author  = {Kang, Sungsam and Kang, Pilsung and Jeong, Seungwon and
             Kwon, Yongwoo and Yang, Taeseok D. and Hong, Jin Hee and
             Kim, Moonseok and Song, Kyung-Deok and Park, Jin Hyoung and
             Lee, Jun Ho and Kim, Myoung Joon and Kim, Ki Hean and
             Choi, Wonshik},
  journal = {Nature Communications},
  volume  = {8},
  pages   = {2157},
  year    = {2017},
  doi     = {10.1038/s41467-017-02117-8}
}

@article{bertolotti2012noninvasive,
  title   = {{Non-invasive imaging through opaque scattering layers}},
  author  = {Bertolotti, Jacopo and van Putten, Elbert G. and
             Blum, Christian and Lagendijk, Ad and Vos, Willem L. and
             Mosk, Allard P.},
  journal = {Nature},
  volume  = {491},
  number  = {7423},
  pages   = {232--234},
  year    = {2012},
  doi     = {10.1038/nature11578}
}

@article{katz2014single,
  title   = {{Non-invasive single-shot imaging through scattering layers and around corners via speckle correlations}},
  author  = {Katz, Ori and Heidmann, Pierre and Fink, Mathias and Gigan, Sylvain},
  journal = {Nature Photonics},
  volume  = {8},
  number  = {10},
  pages   = {784--790},
  year    = {2014},
  doi     = {10.1038/nphoton.2014.189}
}

@article{vellekoop2007focusing,
  title = {{Focusing coherent light through opaque strongly scattering media}},
  author = {Vellekoop, Ivo M. and Mosk, Allard P.},
  journal = {Optics Letters},
  volume = {32},
  number = {16},
  pages = {2309--2311},
  year = {2007},
  doi = {10.1364/OL.32.002309}
}

@article{popoff2010measuring,
  title   = {{Measuring the transmission matrix in optics: An approach to the study and control of light propagation in disordered media}},
  author  = {Popoff, S. M. and Lerosey, G. and Carminati, R. and
             Fink, M. and Boccara, A. C. and Gigan, S.},
  journal = {Physical Review Letters},
  volume  = {104},
  number  = {10},
  pages   = {100601},
  year    = {2010},
  doi     = {10.1103/PhysRevLett.104.100601}
}

@article{katz2014noninvasive,
  title   = {{Noninvasive nonlinear focusing and imaging through strongly scattering turbid layers}},
  author  = {Katz, Ori and Small, Eran and Guan, Yefeng and Silberberg, Yaron},
  journal = {Optica},
  volume  = {1},
  number  = {3},
  pages   = {170--174},
  year    = {2014},
  doi     = {10.1364/OPTICA.1.000170}
}

@article{boniface2019noninvasive,
  title   = {{Noninvasive light focusing in scattering media using speckle variance optimization}},
  author  = {Boniface, Antoine and Blochet, Baptiste and Dong, Jonathan and Gigan, Sylvain},
  journal = {Optica},
  volume  = {6},
  number  = {11},
  pages   = {1381--1385},
  year    = {2019},
  doi     = {10.1364/OPTICA.6.001381}
}

@article{papadopoulos2017scattering,
  title = {{Scattering compensation by focus scanning holographic aberration probing ({F-SHARP})}},
  author = {Papadopoulos, Ioannis N. and Jouhanneau, Jean-S{\'e}bastien and Poulet, James F. A. and Judkewitz, Benjamin},
  journal = {Nature Photonics},
  volume = {11},
  pages = {116--123},
  year = {2017},
  doi = {10.1038/nphoton.2016.252}
}

@article{may2021fast,
  title = {{Fast holographic scattering compensation for deep tissue biological imaging}},
  author = {May, Molly A. and Barr{\'e}, Nicolas and Kummer, Kai K. and Kress, Michaela and Ritsch-Marte, Monika and Jesacher, Alexander},
  journal = {Nature Communications},
  volume = {12},
  pages = {4340},
  year = {2021},
  doi = {10.1038/s41467-021-24666-9}
}

@article{rauer2022scattering,
  title   = {{Scattering correcting wavefront shaping for three-photon microscopy}},
  author  = {Rauer, Bernhard and de Aguiar, Hilton B. and Bourdieu, Laurent and Gigan, Sylvain},
  journal = {Optics Letters},
  volume  = {47},
  number  = {23},
  pages   = {6233--6236},
  year    = {2022},
  doi     = {10.1364/OL.468834}
}

@article{feng1988correlations,
  title   = {{Correlations and Fluctuations of Coherent Wave Transmission through Disordered Media}},
  author  = {Feng, Shechao and Kane, Charles and Lee, Patrick A. and Stone, A. Douglas},
  journal = {Physical Review Letters},
  volume  = {61},
  number  = {7},
  pages   = {834--837},
  year    = {1988},
  doi     = {10.1103/PhysRevLett.61.834}
}

@article{freund1988memory,
  title   = {{Memory Effects in Propagation of Optical Waves through Disordered Media}},
  author  = {Freund, Isaac and Rosenbluh, Michael and Feng, Shechao},
  journal = {Physical Review Letters},
  volume  = {61},
  number  = {20},
  pages   = {2328--2331},
  year    = {1988},
  doi     = {10.1103/PhysRevLett.61.2328}
}

@article{papadopoulos2020dynamic,
  title   = {{Dynamic conjugate {F-SHARP} microscopy}},
  author  = {Papadopoulos, Ioannis N. and Jouhanneau, Jean-Sebastien and
             Takahashi, Naoya and Kaplan, David and Larkum, Matthew and
             Poulet, James and Judkewitz, Benjamin},
  journal = {Light: Science \& Applications},
  volume  = {9},
  pages   = {110},
  year    = {2020},
  doi     = {10.1038/s41377-020-00348-x}
}

@article{boniface2020noninvasive,
  title   = {{Non-invasive focusing and imaging in scattering media with a fluorescence-based transmission matrix}},
  author  = {Boniface, Antoine and Dong, Jonathan and Gigan, Sylvain},
  journal = {Nature Communications},
  volume  = {11},
  pages   = {6154},
  year    = {2020},
  doi     = {10.1038/s41467-020-19696-8}
}

@article{zhu2022large,
  title   = {{Large field-of-view non-invasive imaging through scattering layers using fluctuating random illumination}},
  author  = {Zhu, Lei and Soldevila, Fernando and Moretti, Claudio and
             d'Arco, Alexandra and Boniface, Antoine and Shao, Xiaopeng and
             de Aguiar, Hilton B. and Gigan, Sylvain},
  journal = {Nature Communications},
  volume  = {13},
  pages   = {1447},
  year    = {2022},
  doi     = {10.1038/s41467-022-29166-y}
}

@article{zhao2024single,
  title   = {{Single-pixel transmission matrix recovery via two-photon fluorescence}},
  author  = {Zhao, Shupeng and Rauer, Bernhard and Valzania, Lorenzo and
             Dong, Jonathan and Liu, Ruifeng and Li, Fuli and
             Gigan, Sylvain and de Aguiar, Hilton B.},
  journal = {Science Advances},
  volume  = {10},
  number  = {3},
  pages   = {eadi3442},
  year    = {2024},
  doi     = {10.1126/sciadv.adi3442}
}

@article{duncan1982scanning,
  title   = {{Scanning coherent anti-Stokes Raman microscope}},
  author  = {Duncan, M. D. and Reintjes, J. and Manuccia, T. J.},
  journal = {Optics Letters},
  volume  = {7},
  number  = {8},
  pages   = {350--352},
  year    = {1982},
  doi     = {10.1364/OL.7.000350}
}

@article{zumbusch1999three,
  title   = {{Three-Dimensional Vibrational Imaging by Coherent Anti-Stokes Raman Scattering}},
  author  = {Zumbusch, Andreas and Holtom, Gary R. and Xie, X. Sunney},
  journal = {Physical Review Letters},
  volume  = {82},
  number  = {20},
  pages   = {4142--4145},
  year    = {1999},
  doi     = {10.1103/PhysRevLett.82.4142}
}

@article{ding2026micromolar,
  title={{Micromolar chemical imaging by high-energy low-photodamage coherent anti-Stokes Raman scattering (HELP-CARS)}},
  author={Ding, Guangrui and Sun, Dingcheng and Zhu, Yifan and Tang, Rong and Ni, Hongli and Yuan, Yuhao and Lin, Haonan and Cheng, Ji-Xin},
  journal={arXiv preprint arXiv:2602.09245},
  year={2026},
  doi={10.48550/arXiv.2602.09245}
}

@article{cheng2004coherent,
  title   = {{Coherent Anti-Stokes Raman Scattering Microscopy: Instrumentation, Theory, and Applications}},
  author  = {Cheng, Ji-Xin and Xie, X. Sunney},
  journal = {The Journal of Physical Chemistry B},
  volume  = {108},
  number  = {3},
  pages   = {827--840},
  year    = {2004},
  doi     = {10.1021/jp035693v}
}

@article{evans2004coherent,
  title   = {{Coherent anti-Stokes Raman scattering spectral interferometry: determination of the real and imaginary components of nonlinear susceptibility {$\chi^{(3)}$} for vibrational microscopy}},
  author  = {Evans, Conor L. and Potma, Eric O. and Xie, X. Sunney},
  journal = {Optics Letters},
  volume  = {29},
  number  = {24},
  pages   = {2923--2925},
  year    = {2004},
  doi     = {10.1364/OL.29.002923}
}

@article{vartiainen2006direct,
  title   = {{Direct extraction of Raman line-shapes from congested {CARS} spectra}},
  author  = {Vartiainen, Erik M. and Rinia, Hilde A. and M{\"u}ller, Michiel and Bonn, Mischa},
  journal = {Optics Express},
  volume  = {14},
  number  = {8},
  pages   = {3622--3630},
  year    = {2006},
  doi     = {10.1364/OE.14.003622}
}

@article{liu2009broadband,
  title   = {{Broadband {CARS} spectral phase retrieval using a time-domain {Kramers--Kronig} transform}},
  author  = {Liu, Yuexin and Lee, Young Jong and Cicerone, Marcus T.},
  journal = {Optics Letters},
  volume  = {34},
  number  = {9},
  pages   = {1363--1365},
  year    = {2009},
  doi     = {10.1364/OL.34.001363}
}

@article{berto2012wide,
  title   = {{Wide-Field Vibrational Phase Imaging}},
  author  = {Berto, Pascal and Gachet, David and Bon, Pierre and Monneret, Serge and Rigneault, Herv{\'e}},
  journal = {Physical Review Letters},
  volume  = {109},
  number  = {9},
  pages   = {093902},
  year    = {2012},
  doi     = {10.1103/PhysRevLett.109.093902}
}

@article{zhao2025computational,
  title   = {{Computational field-resolved coherent chemical imaging}},
  author  = {Zhao, Shupeng and Chibani, Lea and Chandler, Edward and Liu, Fangyu and Hu, Jianqi and Valzania, Lorenzo and Kamilov, Ulugbek S. and de Aguiar, Hilton B.},
  journal = {Nature Communications},
  volume  = {16},
  pages   = {7406},
  year    = {2025},
  doi     = {10.1038/s41467-025-62716-8}
}

@article{camp2014high,
  title = {{High-speed coherent {Raman} fingerprint imaging of biological tissues}},
  author = {Camp, Jr., Charles H. and Lee, Young Jong and Heddleston, John M. and Hartshorn, Christopher M. and Hight Walker, Angela R. and Rich, Jeremy N. and Lathia, Justin D. and Cicerone, Marcus T.},
  journal = {Nature Photonics},
  volume = {8},
  pages = {627--634},
  year = {2014},
  doi = {10.1038/nphoton.2014.145}
}

@article{tian2022noninvasive,
  title = {{Non-invasive chemically selective energy delivery and focusing inside a scattering medium guided by {Raman} scattering}},
  author = {Tian, Bingxin and Rauer, Bernhard and Boniface, Antoine and Han, Jun and Gigan, Sylvain and de Aguiar, Hilton B.},
  journal = {Optics Letters},
  volume = {47},
  number = {9},
  pages = {2145--2148},
  year = {2022},
  doi = {10.1364/OL.456411}
}

@article{munoz2025confocal,
  title = {{Confocal {Raman} Microscopy with Adaptive Optics}},
  author = {Mu{\~n}oz-Bola{\~n}os, Juan David and Rajaeipour, Pouya and Kummer, Kai and Kress, Michaela and Ataman, {\c{C}}a{\u{g}}lar and Ritsch-Marte, Monika and Jesacher, Alexander},
  journal = {ACS Photonics},
  volume = {12},
  number = {1},
  pages = {176--184},
  year = {2025},
  doi = {10.1021/acsphotonics.4c01432}
}

@article{paniagua2018enhanced,
  title = {{Enhanced deep detection of Raman scattered light by wavefront shaping}},
  author = {Paniagua-Diaz, Alba M. and Ghita, Adrian and Vettenburg, Tom and Stone, Nick and Bertolotti, Jacopo},
  journal = {Optics Express},
  volume = {26},
  number = {26},
  pages = {33565--33574},
  year = {2018},
  doi = {10.1364/OE.26.033565}
}

@article{thompson2016wavefront,
  title = {{Wavefront shaping enhanced Raman scattering in a turbid medium}},
  author = {Thompson, Jonathan V. and Throckmorton, Graham A. and Hokr, Brett H. and Yakovlev, Vladislav V.},
  journal = {Optics Letters},
  volume = {41},
  number = {8},
  pages = {1769--1772},
  year = {2016},
  doi = {10.1364/OL.41.001769}
}

@article{wright2007adaptive,
  title = {{Adaptive optics for enhanced signal in {CARS} microscopy}},
  author = {Wright, Amanda J. and Poland, Simon P. and Girkin, John M. and Freudiger, Christian W. and Evans, Conor L. and Xie, X. Sunney},
  journal = {Optics Express},
  volume = {15},
  number = {26},
  pages = {18209--18219},
  year = {2007},
  doi = {10.1364/OE.15.018209}
}

@article{wang2024stimulated,
  title = {{Stimulated {Raman} scattering microscopy with phase-controlled light focusing and aberration correction for rapid and label-free, volumetric deep tissue imaging}},
  author = {Wang, Weiqi and Huang, Zhiwei},
  journal = {Opto-Electronic Advances},
  volume = {7},
  pages = {240064},
  year = {2024},
  doi = {10.29026/oea.2024.240064}
}

@article{wang2025polychromatic,
  title = {{Polychromatic Adaptive Optics-Assisted Stimulated {Raman} Scattering Microscopy Enables Deep Tissue Chemical Imaging}},
  author = {Wang, Weiqi and Huang, Zhiwei},
  journal = {Laser \& Photonics Reviews},
  volume = {19},
  number = {24},
  pages = {e01022},
  year = {2025},
  doi = {10.1002/lpor.202501022}
}

@article{hofer2020coherent,
  title = {{Coherent Anti-Stokes {Raman} Scattering Through Thick Biological Tissues by Single-Wavefront Shaping}},
  author = {Hofer, Matthias and Shivkumar, Siddarth and El Waly, Bilal and Brasselet, Sophie},
  journal = {Physical Review Applied},
  volume = {14},
  number = {2},
  pages = {024019},
  year = {2020},
  doi = {10.1103/PhysRevApplied.14.024019}
}

@article{lim2022adaptive,
  title = {{Adaptive Optical Coherent {Raman} Imaging of Axons through Mouse Cranial Bone}},
  author = {Lim, Jong Min and Yoon, Seokchan and Kim, Seho and Choi, Youngjin and Hong, Jin Hee and Choi, Wonshik and Cho, Minhaeng},
  journal = {bioRxiv},
  year = {2022},
  pages = {2022.09.14.507912},
  doi = {10.1101/2022.09.14.507912},
  note = {Preprint}
}

@article{jesacher2014colour,
  title={{Colour hologram projection with an SLM by exploiting its full phase modulation range}},
  author={Jesacher, Alexander and Bernet, Stefan and Ritsch-Marte, Monika},
  journal={Optics express},
  volume={22},
  number={17},
  pages={20530--20541},
  year={2014},
  publisher={Optical Society of America}
}

@article{Evans2005,
  title = {{Chemical Imaging of Tissue {\emph{in Vivo}} with Video-Rate Coherent Anti-{{Stokes Raman}} Scattering Microscopy}},
  author = {Evans, Conor L. and Potma, Eric O. and Puoris'haag, Mehron and C{\^o}t{\'e}, Daniel and Lin, Charles P. and Xie, X. Sunney},
  year = 2005,
  month = nov,
  journal = {Proceedings of the National Academy of Sciences},
  volume = {102},
  number = {46},
  pages = {16807--16812},
  publisher = {Proceedings of the National Academy of Sciences},
  doi = {10.1073/pnas.0508282102},
  urldate = {2024-10-13},
  copyright = {Copyright \copyright{} 2005, The National Academy of Sciences},
  langid = {english}
}

@article{Saar2010,
  title = {{Video-{{Rate Molecular Imaging}} in {{Vivo}} with {{Stimulated Raman Scattering}}}},
  author = {Saar, Brian G. and Freudiger, Christian W. and Reichman, Jay and Stanley, C. Michael and Holtom, Gary R. and Xie, X. Sunney},
  year = 2010,
  month = dec,
  journal = {Science},
  volume = {330},
  number = {6009},
  pages = {1368--1370},
  publisher = {American Association for the Advancement of Science},
  issn = {0036-8075},
  doi = {10.1126/science.1197236},
  pmid = {21127249}
}

@article{vesga2019focusing,
  title={{Focusing large spectral bandwidths through scattering media}},
  author={Vesga, Arturo G and Hofer, Matthias and Balla, Naveen Kumar and De Aguiar, Hilton B and Guillon, Marc and Brasselet, Sophie},
  journal={Optics express},
  volume={27},
  number={20},
  pages={28384--28394},
  year={2019},
  publisher={Optical Society of America}
}

@article{dudovich2002single,
  title = {{Single-pulse coherently controlled nonlinear Raman spectroscopy and microscopy}},
  author = {Dudovich, Nirit and Oron, Dan and Silberberg, Yaron},
  journal = {Nature},
  volume = {418},
  pages = {512--514},
  year = {2002},
  doi = {10.1038/nature00933}
}

@article{oron2002single,
  title = {{Single-Pulse Phase-Contrast Nonlinear Raman Spectroscopy}},
  author = {Oron, Dan and Dudovich, Nirit and Silberberg, Yaron},
  journal = {Physical Review Letters},
  volume = {89},
  pages = {273001},
  year = {2002},
  doi = {10.1103/PhysRevLett.89.273001}
}

@article{lu2015label,
  title={{Label-free {DNA} imaging in vivo with stimulated Raman scattering microscopy}},
  author={Lu, Fa-Ke and Basu, Srinjan and Igras, Vivien and Hoang, Mai P and Ji, Minbiao and Fu, Dan and Holtom, Gary R and Neel, Victor A and Freudiger, Christian W and Fisher, David E and Xie, X Sunney},
  journal={Proceedings of the National Academy of Sciences},
  volume={112},
  number={37},
  pages={11624--11629},
  year={2015},
  doi={10.1073/pnas.1515121112}
}

@article{soffer2025single,
  title={{Single pulse coherent anti-stokes raman super-resolved image scanning microscopy}},
  author={Soffer, Yahel and Oron, Dan},
  journal={ACS Photonics},
  volume={12},
  number={10},
  pages={5697--5704},
  year={2025},
  publisher={ACS Publications}
}
\clearpage
\endgroup
\onecolumn
\restoregeometry
\clearpage
\setcounter{figure}{0}
\setcounter{section}{0}
\renewcommand{\thefigure}{S\arabic{figure}}
\renewcommand{\theHfigure}{S\arabic{figure}}
\renewcommand{\thesection}{S\arabic{section}}
\renewcommand{\theHsection}{S\arabic{section}}
\renewcommand{\theequation}{S\arabic{equation}}
\section*{Supplementary Information}
\addcontentsline{toc}{section}{Supplementary Information}
\section{Analysis of wavefront control efficiency with a single SLM (proposed method)}

To quantify the wavefront control efficiency of the proposed single-SLM approach, we compared its simulated focusing performance with that of two independent ideal SLMs, each providing perfect phase compensation at one wavelength. We considered two independent random phase distributions at 785 and 1030~nm, each comprising $16 \times 16$ segments. For the proposed single-SLM configuration, the available optical-path modulation range was $0$--$3.2~\mu\mathrm{m}$. The phase modulation at wavelength $\lambda$ was therefore constrained by $\phi_{\lambda}=2\pi d/\lambda$, where $d$ denotes the optical-path modulation of each segment. For each segment, $d$ was determined using Table~\ref{tab:mask_selection} in the main text to construct a single SLM mask that approximately compensates the target phase distributions at both wavelengths.

\begin{figure}[htbp]
    \centering
    \includegraphics[width=0.8\textwidth]{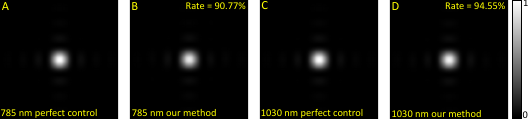}
    \caption{
    \textbf{Wavefront control efficiency of the proposed single-SLM approach (simulation).}
    (A, C) Focal-plane intensity distributions obtained with independent ideal SLMs providing perfect phase compensation at 785~nm (A) and 1030~nm (C).
    (B, D) Corresponding results obtained using the proposed single-SLM approach, yielding relative focal intensities of 90.77\% at 785~nm (B) and 94.55\% at 1030~nm (D).
    The simulations used two independent random phase distributions comprising $16 \times 16$ uniformly illuminated segments.
    Intensities are normalized to the ideal focal intensity at the corresponding wavelength.
    All panels show the same range of normalized focal coordinates; zero-padding was used to increase focal-plane sampling density.
    }
    \label{fig:fig_sup1}
\end{figure}

The focal-plane intensity distributions were calculated by Fourier transforming the compensated fields. We defined the relative wavefront control efficiency as
\begin{equation}
    \eta_{\lambda}
    =
    \frac{I_{\lambda}^{\mathrm{single}}(0)}
         {I_{\lambda}^{\mathrm{ideal}}(0)},
    \label{eq:single_slm_efficiency}
\end{equation}
where $I_{\lambda}^{\mathrm{single}}(0)$ and $I_{\lambda}^{\mathrm{ideal}}(0)$ denote the intensities at the target focus obtained with the single SLM and an independent ideal SLM, respectively, under identical illumination conditions. For the simulated realization shown in Fig.~\ref{fig:fig_sup1}, the single-SLM approach retained 90.77\% and 94.55\% of the ideal focal intensity at 785 and 1030~nm, respectively. These results demonstrate that the proposed method permits simultaneous wavefront control at both wavelengths with only a modest reduction in focal intensity relative to two independent ideal SLMs.

\section{Spectral acquisition and retrieval}
\begin{figure}
\centering
\includegraphics[width=.92\textwidth]{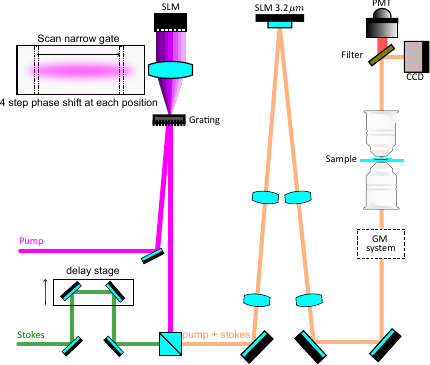}
\caption{
Experimental setup for coherent anti-Stokes Raman scattering (CARS)-guided wavefront shaping and spectral acquisition. The pump/probe arm incorporates a standard 4$f$ pulse shaper comprising a diffraction grating, a cylindrical lens, and a spatial light modulator (SLM). The inset illustrates a narrow spectral phase gate scanned across the pump/probe spectrum, with four-step phase modulation applied at each gate position. The Stokes pulse shaper is not shown. After combining the pump/probe and Stokes beams, a two-lens telescope expands their diameters by a factor of 2.5 before the SLM (3.2~$\mu$m). A second telescope reduces the beam diameters by the same factor after the DM, before the galvanometric mirror (GM) scanning system. PMT, photomultiplier tube; CCD, charge-coupled device camera.
}
\label{fig:sup2}
\end{figure}

The pulse-shaping configuration is illustrated in Fig.~\ref{fig:sup2}. We use a broadband pump/probe beam with a tunable central wavelength near 791~nm. Its spectral bandwidth is controlled by the spatial light modulator (SLM) in the pulse shaper, with a maximum available bandwidth of approximately 15~nm. A separate pulse shaper in the Stokes arm narrows the Stokes spectrum to a bandwidth of approximately 1~nm centered at 1030~nm. Adjusting the pump/probe bandwidth changes the relative contributions of the nonresonant and vibrationally resonant responses to the detected CARS signal \cite{camp2014high}. In our excitation configuration, increasing the pump/probe bandwidth favors the nonresonant contribution relative to individual vibrational resonances.

The choice of excitation bandwidth depends on the objective of wavefront optimization. To preferentially focus on a particular chemical species, narrowband pump and Stokes beams can be tuned to a characteristic vibrational resonance to provide chemically selective feedback. Here, our objective is instead to restore a focus near the nominal beam waist within the geometrical excitation envelope retained after scattering \cite{vesga2019focusing}. We therefore seek to reduce the dependence of the feedback on local chemical composition. During wavefront shaping, we use the full 15-nm pump/probe bandwidth to favor broadly distributed nonresonant feedback and reduce the influence of differences in vibrational resonance strength between sample components.

After wavefront optimization, the spatial wavefront correction is kept unchanged, and spectral information is acquired by spectrum phase modulation in the pump/probe pulse shaper. The 15-nm spectral range is divided into ten narrow spectral gates. For each gate, the SLM applies four phase shifts,
$\phi=0,\pi/2,\pi,3\pi/2$, while leaving the phase outside the gate unchanged. The modulated pump/probe spectrum can be written as
\begin{equation}
E_{\mathrm{p},j}^{(\phi)}(\omega)
=
E_{\mathrm{p}}(\omega)
\left[1-G_j(\omega)+G_j(\omega)e^{i\phi}\right],
\label{eq:si_gate}
\end{equation}
where $G_j(\omega)$ equals one within gate $j$ and zero elsewhere. The narrow spectral component corresponds to a temporally extended, picosecond-scale field, whereas the remaining broadband component retains a short, femtosecond-scale temporal envelope. Their interactions with the narrowband Stokes field generate CARS contributions that interfere, allowing the spectral response to be probed through phase stepping \cite{oron2002single,soffer2025single,zhao2025computational}.

To describe the retrieval, we use an approximate two-component interference model. At a given image position, the detected anti-Stokes field is written as
\begin{equation}
E_{\mathrm{AS},j}(\omega_{\mathrm{AS}},\phi)
\simeq
B_j(\omega_{\mathrm{AS}})
+
S_j(\omega_{\mathrm{AS}})e^{i\phi},
\label{eq:si_field}
\end{equation}
where $B_j$ denotes the effective broadband reference contribution and $S_j$ denotes the contribution associated with the selected gate. This model retains the principal phase-dependent interference term; because the shaped beam serves as both pump and probe, it is an approximation to the full nonlinear mixing process.

The photomultiplier measures the spectrally integrated CARS intensity,
\begin{equation}
I_j(\phi)
=
I_{\mathrm{dc},j}
+
2\operatorname{Re}\!\left[C_j e^{i\phi}\right],
\qquad
C_j=
\int B_j^*(\omega_{\mathrm{AS}})
S_j(\omega_{\mathrm{AS}})
\,\mathrm{d}\omega_{\mathrm{AS}},
\label{eq:si_interference}
\end{equation}
where $I_{\mathrm{dc},j}$ is independent of the applied phase. The complex interference term is obtained from the four measurements as
\begin{equation}
C_j=
\frac{I_j(0)-I_j(\pi)}{4}
+
i\,\frac{I_j(3\pi/2)-I_j(\pi/2)}{4}.
\label{eq:si_four_step}
\end{equation}

Each gate probes a finite interval of Raman shifts centered approximately at
$\Omega_j=\omega_j-\omega_{\mathrm{s}}$, where $\omega_j$ is the gate center frequency and $\omega_{\mathrm{s}}$ is the Stokes frequency. Under a narrow-gate approximation, the recovered interference term can be expressed as
\begin{equation}
C_j \simeq K_j\,\overline{\chi}^{(3)}(\Omega_j),
\label{eq:si_chi}
\end{equation}
where $\overline{\chi}^{(3)}$ denotes the susceptibility averaged over the effective spectral response of the gate and Stokes pulse. The excitation spectrum is measured independently, and its amplitude weighting is corrected in the spectral retrieval. The spectral phase is compensated before applying the phase gates, yielding a nearly transform-limited pump/probe pulse. After this calibration, the complex factor $K_j$ accounts for the broadband reference.

The broadband reference is generated within the sample and is not an independently calibrated, purely nonresonant field. Consequently, the recovered spectrum is a reference-weighted approximation to $\chi^{(3)}$, rather than an absolute measurement of the susceptibility. When the reference is predominantly nonresonant and its phase varies weakly across the measured band, the imaginary quadrature approximately reproduces the vibrational spectral features. This approximation is used here to distinguish the chemical components of the sample.

Repeating the four-step measurement for all ten gates provides ten complex spectral samples at each image position, requiring 40 intensity measurements per position. Applying this procedure across the galvanometer-scanned field of view yields a complex hyperspectral dataset while preserving the spatial wavefront correction throughout the acquisition.  

\section{Chemical image reconstruction}

\begin{figure}
\centering
\includegraphics[width=\textwidth]{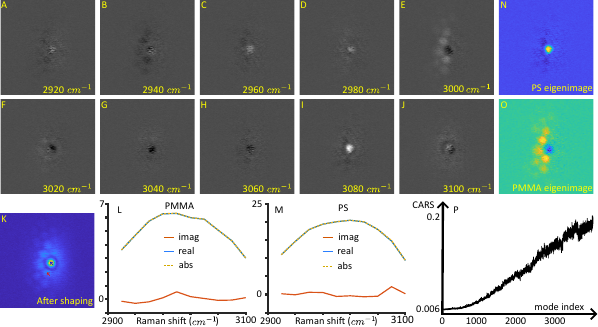}
\caption{
Supplementary hyperspectral imaging data for Fig.~\ref{fig:fig2} of the main text.
\textbf{(A--J)} Imaginary component of the retrieved reference-weighted susceptibility, $\mathrm{Im}\{\chi^{(3)}\}$, at ten Raman shifts across the measured spectral range.
\textbf{(K)} CARS image after wavefront shaping, with markers indicating the positions used for spectral extraction.
\textbf{(L,M)} Retrieved complex spectra of PMMA (L) and PS (M), showing the imaginary part (red), real part (blue), and magnitude (orange dashed).
\textbf{(N,O)} Chemical eigenimages of PS (N) and PMMA (O), obtained by pseudoinverse-based spectral unmixing using the imaginary spectra in (L,M).
\textbf{(P)} CARS signal during alternating optimization of the pump and Stokes wavefronts.
}
\label{fig:sup3}
\end{figure}

Figure~\ref{fig:sup3} provides supplementary data for the chemical imaging experiment shown in Fig.~\ref{fig:fig2} of the main text. Following wavefront optimization, each image is acquired by galvanometer scanning over $100\times100$ pixels in 1~s. For each spectral gate, four images are recorded sequentially with phase shifts of $0$, $\pi/2$, $\pi$, and $3\pi/2$. The gate is then moved to the next spectral position, and the procedure is repeated. Acquisition over ten spectral gates therefore requires 40 images, corresponding to a nominal acquisition time of 40~s. To improve the signal-to-noise ratio, the full acquisition sequence is repeated over approximately 5~min, and the resulting datasets are averaged. The spatial wavefront correction remains unchanged throughout the measurement.

Four-step phase retrieval at each pixel yields a complex hyperspectral dataset containing ten spectral channels. Its imaginary part gives the spectrally resolved images shown in Fig.~\ref{fig:sup3}A--J. Complex spectra extracted at the two positions marked in the optimized CARS image (Fig.~\ref{fig:sup3}K) are shown for PMMA and PS in Fig.~\ref{fig:sup3}L and M, respectively. The real part and magnitude are substantially larger than the imaginary part, indicating a strong nonresonant contribution under this excitation configuration. Nevertheless, the imaginary component retains the characteristic vibrational features of the two polymers and provides the chemical contrast required for their discrimination.

Chemical eigenimages are obtained by linear spectral unmixing of the imaginary hyperspectral data. We reshape the imaginary component of the data cube into a matrix $\mathbf{H}\in\mathbb{R}^{10\times10000}$, whose columns contain the spectra at individual image pixels. The imaginary spectra of PS and PMMA extracted from Fig.~\ref{fig:sup3}M and L form the columns of the reference matrix
\begin{equation}
\mathbf{S}=
\begin{bmatrix}
s_{\mathrm{PS}}(\Omega_1) & s_{\mathrm{PMMA}}(\Omega_1)\\
\vdots & \vdots\\
s_{\mathrm{PS}}(\Omega_{10}) & s_{\mathrm{PMMA}}(\Omega_{10})
\end{bmatrix}.
\end{equation}
Assuming that the spectrum at each pixel is a linear combination of these two reference spectra, we write
\begin{equation}
\mathbf{H}\approx\mathbf{S}\mathbf{C}.
\end{equation}
The component coefficients are estimated by
\begin{equation}
\mathbf{C}=\mathbf{S}^{+}\mathbf{H},
\end{equation}
where $\mathbf{S}^{+}$ denotes the Moore--Penrose pseudoinverse of $\mathbf{S}$. Reshaping the two rows of $\mathbf{C}$ into $100\times100$ images yields the PS and PMMA chemical eigenimages shown in Fig.~\ref{fig:sup3}N and O, respectively.

These maps represent spectral similarity to the selected reference components rather than quantitative concentration estimates.

The corresponding CARS-feedback optimization trace is shown in Fig.~\ref{fig:sup3}P, illustrating the signal increase during alternating optimization of the pump and Stokes wavefronts.

\section{Supplementary wavefront-shaping and imaging results}

\begin{figure}
\centering
\includegraphics[width=0.8\textwidth]{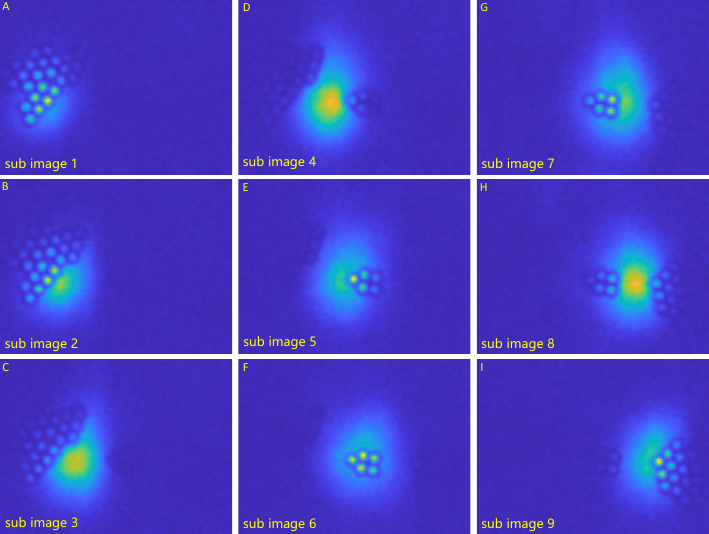}
\caption{
Complete set of subimages acquired during successive CARS-guided wavefront optimizations for the experiment shown in Fig.~\ref{fig:fig3} of the main text.
\textbf{(A--I)} CARS subimages recorded after the first through ninth optimizations, respectively, for PS beads immersed in deuterated DMSO. Between optimizations, the focus is displaced within the current memory-effect range while retaining the preceding wavefront correction. Direct averaging of these nine subimages yields the extended image in Fig.~\ref{fig:fig3}B of the main text, without additional image registration or stitching.
}
\label{fig:sup4}
\end{figure}

Figure~\ref{fig:sup4} shows all nine subimages acquired during the successive wavefront optimizations in the PS bead sample presented in Fig.~\ref{fig:fig3} of the main text. Each optimization restores a local imaging region after displacement of the focus within the preceding memory-effect range. The subimages reveal different parts of the bead distribution and are directly averaged in the same scan coordinate system to produce the extended image, without additional localization, registration, or stitching. Their spatial consistency supports the interpretation that successive optimizations reinforce the residual focus at the displaced position.

\begin{figure}
\centering
\includegraphics[width=0.7\textwidth,height=.67\textheight,keepaspectratio]{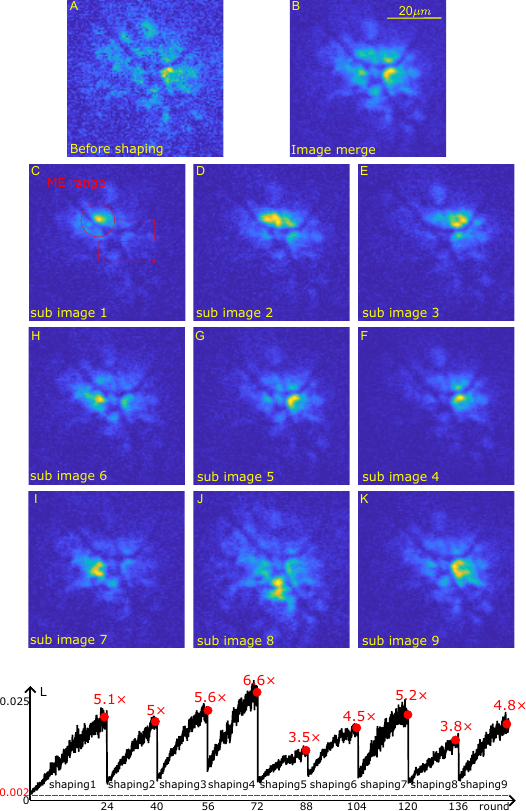}
\caption{
Supplementary data for imaging beyond the memory-effect range in chicken tissue (Fig.~\ref{fig:fig4}D--F of the main text).
\textbf{(A,B)} CARS image before wavefront shaping (A) and extended image obtained by directly averaging nine optimized subimages without additional registration or stitching (B).
\textbf{(C--K)} Subimages acquired after nine successive wavefront optimizations, arranged along the serpentine scan trajectory. The red circle in (C) indicates the approximate memory-effect range, and the red arrows show the scan trajectory.
\textbf{(L)} CARS signal during the nine successive optimizations, with the enhancement factor indicated for each step. The red dashed line marks the initial unoptimized signal level. Scale bar in (B), 20~$\mu$m.
}
\label{fig:sup5}
\end{figure}

\begin{figure}
\centering
\includegraphics[width=0.7\textwidth,height=.67\textheight,keepaspectratio]{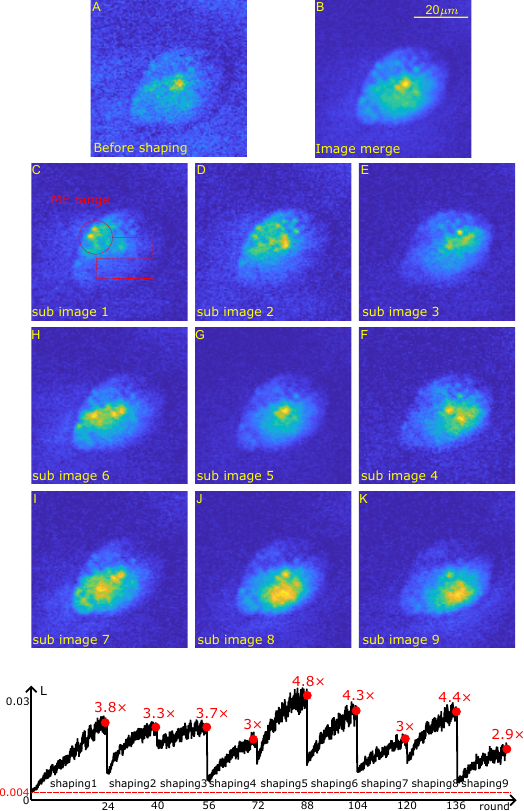}
\caption{
Additional demonstration of CARS imaging beyond the memory-effect range in chicken tissue, acquired at the same nominal depth of approximately 700~$\mu$m as in Fig.~\ref{fig:sup5}.
\textbf{(A,B)} CARS image before wavefront shaping (A) and extended image obtained by directly averaging nine optimized subimages without additional registration or stitching (B).
\textbf{(C--K)} Subimages acquired after nine successive wavefront optimizations, arranged along the serpentine scan trajectory. The red circle in (C) indicates the approximate memory-effect range, and the red arrows show the scan trajectory.
\textbf{(L)} CARS signal during the nine successive optimizations, with the enhancement factor indicated for each step. The red dashed line marks the initial unoptimized signal level. Scale bar in (B), 20~$\mu$m.
}
\label{fig:sup6}
\end{figure}

\begin{figure}
\centering
\includegraphics[width=0.7\textwidth,height=.67\textheight,keepaspectratio]{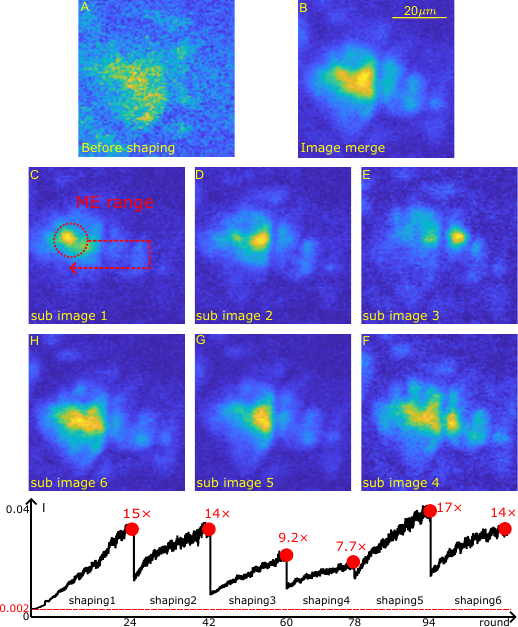}
\caption{
Additional demonstration of CARS imaging beyond the memory-effect range in chicken tissue at a nominal depth of approximately 700~$\mu$m.
\textbf{(A,B)} CARS image before wavefront shaping (A) and extended image obtained by directly averaging six optimized subimages without additional registration or stitching (B).
\textbf{(C--H)} Subimages acquired after six successive wavefront optimizations, arranged along the serpentine scan trajectory. The red circle in (C) indicates the approximate memory-effect range, and the dashed arrows show the scan trajectory. The effective memory-effect range in tissue is generally anisotropic: its size and shape depend on the local scattering geometry, including the orientation and organization of muscle structures along the excitation path to the target. The corrected regions in this dataset exhibit pronounced directional dependence.
\textbf{(I)} CARS signal during the six successive optimizations, with enhancement factors ranging from 7.7 to 17, as indicated on the trace. The red dashed line marks the initial unoptimized signal level. Scale bar in (B), 20~$\mu$m.
}
\label{fig:sup7}
\end{figure}

Figures~\ref{fig:sup5}--\ref{fig:sup7} provide supplementary results for imaging beyond the memory-effect range in chicken tissue at a nominal depth of approximately 700~$\mu$m. Figure~\ref{fig:sup5} contains the complete set of nine subimages and optimization traces corresponding to Fig.~\ref{fig:fig4}D--F of the main text. Figures~\ref{fig:sup6} and \ref{fig:sup7} show two additional datasets comprising nine and six successive optimizations, respectively. In each case, directly averaging the subimages extends the imaged region beyond that accessible with a single correction. The optimization traces show that the preceding correction remains partially effective after displacement, allowing subsequent optimizations to start above the initial unoptimized signal level. Figure~\ref{fig:sup7} exhibits stronger signal enhancements, ranging from 7.7 to 17, together with pronounced directional dependence of the corrected imaging regions. The effective memory-effect region in tissue is generally anisotropic: its extent and shape depend on the local scattering geometry, including the orientation and organization of muscle structures along the excitation path to the target.

\begin{figure}
\centering
\includegraphics[width=0.9\textwidth]{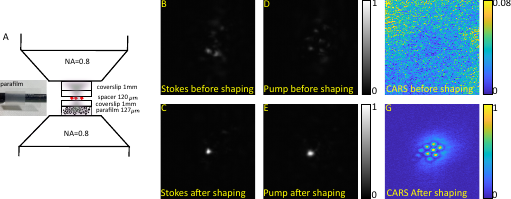}
\caption{
Changes in the linear speckle patterns before and after wavefront shaping for CARS imaging.
\textbf{(A)} Experimental geometry. The sample consists of PS beads (4.5~$\mu$m in diameter) immersed in deuterated DMSO. A Parafilm scattering layer is placed only on the illumination side, allowing direct observation of the linear speckle patterns of both excitation beams from the collection side before and after wavefront shaping. The inset shows a photograph of the Parafilm.
\textbf{(B,C)} Stokes intensity distributions before (B) and after (C) wavefront shaping.
\textbf{(D,E)} Pump intensity distributions before (D) and after (E) wavefront shaping.
\textbf{(F,G)} CARS images before (F) and after (G) wavefront shaping. Optimization produces localized foci at both excitation wavelengths and restores the bead image, with a CARS signal enhancement factor of 30.
}
\label{fig:sup8}
\end{figure}

Figure~\ref{fig:sup8} examines the changes in the linear excitation fields accompanying CARS image recovery. The sample consists of 4.5~$\mu$m PS beads immersed in deuterated DMSO. This experiment uses a Parafilm scattering layer only on the illumination side, allowing the transmitted pump and Stokes intensity distributions to be directly observed from the collection side. Before optimization, both excitation fields exhibit scattered intensity patterns. After CARS-guided wavefront shaping, localized foci emerge at both wavelengths, accompanied by recovery of the bead image and a 30-fold enhancement of the CARS signal. These measurements provide direct evidence of refocusing of both excitation fields during CARS-feedback optimization.

\end{document}